\documentclass[letterpaper,twocolumn,10pt]{article}
\usepackage[letterpaper, textwidth=7in, textheight=9.25in, top=0.75in, columnsep=0.33in]{geometry}
\usepackage{amsmath} 
\usepackage{newtxtext, newtxmath} 
\usepackage{graphicx} 
\usepackage{mathtools} 
\usepackage{algorithm}
\usepackage{algpseudocode}
\usepackage{booktabs} 
\usepackage{makecell} 
\usepackage{placeins} 
\usepackage{dblfloatfix} 
\usepackage{caption} 
\usepackage[authoryear, round]{natbib} 
\usepackage{titlesec}
\usepackage[hyphens]{url}
\usepackage[colorlinks, citecolor=blue, linkcolor=blue, urlcolor=blue]{hyperref}
\DeclareMathOperator*{\argmax}{arg\,max}

\setcitestyle{aysep={}, citesep={;}}

\titleformat{\section}{\large\bfseries\centering}{\thesection}{0.6em}{}
\titlespacing*{\section}{0pt}{1.4em}{0.8em}
\titleformat{\subsection}{\normalsize\bfseries}{\thesubsection}{0.6em}{}
\titlespacing*{\subsection}{0pt}{1.1em}{0.5em}
\titleformat{\subsubsection}[runin]{\normalsize\bfseries}{}{0pt}{}
\titlespacing*{\subsubsection}{0pt}{0.8em}{0.8em}

\title{Reinforcement Learning of Active Weights for Portfolio Optimization}
\author{Joshua Rosaler, Keiko Kimura, Hanyi Chen, Guanchao Feng, Dan Mbanga}
\date{\today} 
\newcommand{\affiliations}{BlackRock, Inc.,  New York, NY}
\makeatletter
\renewcommand{\@maketitle}{%
  \newpage\null\vskip 0.5em
  \begin{center}
    {\fontsize{14.4}{17}\selectfont\bfseries \@title\par}
    \vskip 1em
    {\fontsize{12}{14}\selectfont\bfseries \@author\par}
    \vskip 0.3em
    {\normalsize \affiliations\par}
    \vskip 0.3em
    {\normalsize \@date\par}
  \end{center}
  \vskip 1.5em}
\makeatother

\renewenvironment{abstract}
  {\begin{center}\normalsize\bfseries Abstract\end{center}\vspace{-0.6em}
   \small\list{}{\leftmargin=0.25in \rightmargin=0.25in}\item\relax}
  {\endlist\vspace{0.5em}}

\begin{document}

\pagestyle{empty} 
\maketitle
\thispagestyle{empty}

\begin{abstract}
While most work on reinforcement learning for portfolio optimization assumes an action space of next-timestep portfolio
weights, this study explores a novel approach in which the action space consists of recommended \textit{active} weights
with respect to a given benchmark. By asking the RL agent to learn only \textit{tilts}
with respect to a given set of benchmark weights rather than full portfolio weights, this approach reduces the burden
placed on the RL agent in its goal to surpass the benchmark. Focusing on information ratio as the central measure of
out-of-sample performance, we introduce the differential information ratio - a straightforward generalization to the
context of active management of \cite{moody1998performance}'s differential Sharpe ratio - as our reward function. Like
\cite{sood2026deep}, who use the differential Sharpe ratio for their RL reward, we compare our RL approach to
strategies based on traditional mean-variance-optimization (MVO) methods, but within the context of an active management
approach, where the RL agent learns active weights with respect to a given benchmark and the reward is defined
specifically with respect to the benchmark. As a proof of concept, we implement our study on a
universe of 11 SPY GICs sector ETFs for both a cap-weighted benchmark (SPY), and an equal-weighted benchmark, showing
that our active RL-based methodology surpasses both benchmarks and the corresponding active
MVO-based strategies.
\end{abstract}

\section{Introduction}

The field of reinforcement learning (RL) is a branch of machine learning and artificial intelligence aimed at having an
agent - i.e., an automated decision-making algorithm - learn from experience to maximize some measure of cumulative
reward through
the actions that it chooses. RL has been applied with great
success across fields ranging from self-driving cars to robotics, game play, and advertising. Like many financial
applications, the task of portfolio management is straightforwardly formulated as a sequential decision-making process
whose aim is to maximize some measure of total reward over some time horizon: each decision seeks to rebalance portfolio
weights for the purpose of optimizing some measure of total reward such as the
portfolio's total return, its Sharpe ratio, its information ratio with respect to some benchmark portfolio, or some
other measure of risk-adjusted return, over multiple timesteps. Portfolio optimization
is therefore a natural arena for the application of reinforcement learning, and indeed there exists an extensive
literature on the subject (see Section \ref{related_work}).

Within the field of portfolio management, two broad classes of approach, associated respectively with the fields of
``total'' and ``active" portfolio management, are often distinguished. The ``total'' approach seeks to optimize the
portfolio weights to maximize a measure of risk-adjusted return. The out-of-sample performance of such approaches is
conventionally measured using the Sharpe ratio, total return, and related metrics that can be computed without reference
to a benchmark. The ``active" approach to portfolio management, by contrast, seeks to
optimize only the \textit{active} portfolio weights with respect to a chosen benchmark - i.e., the portfolio weights
minus the benchmark weights - for the purpose of maximizing some benchmark-relative measure of performance. In the
context of active management, the out-of-sample performance metric that tends to be of greatest interest is the
information ratio (IR). The IR is similar to the Sharpe ratio, but relies on portfolio performance relative to a
variable benchmark rate of return instead of a risk-free rate as the Sharpe ratio does.

Within the area of reinforcement learning for portfolio optimization, nearly all approaches discussed in the literature
focus on total-portfolio approaches, in which the RL agent's policy is usually trained to output the recommended
portfolio weights for the next rebalance. The exploration of active approaches within the RL literature is surprsingly
thin; in this area, we are only aware of the recent work of \cite{yu2026hierarchical}, which explores a hybrid of active
and total approaches in which the RL policy outputs active weights specifically with respect an equal-weighted
benchmark, while the reward function and evaluation metrics used in their study reflect total portfolio performance
measures.

In this study, we introduce a fully active, generic framework for applying RL to portfolio optimization. Our approach
generalizes to arbitrary benchmark portfolios with dynamic weights, rather than being restricted to the static,
equal-weighted benchmark. The differential information ratio reward function that we introduce is formulated purely in
terms of active quantities such as active return and tracking error, and enables the agent to learn directly during
training to maximize the information ratio, the performance metric that is typically of greatest interest in active
management.

Traditionally, both the total and active approaches to portfolio management employ techniques of
mean-variance optimization (MVO) drawn from the wider area of Markowitz Portfolio Theory (MPT), which often rest on
simplifying assumptions such as linearity and Gaussianity. Like the recent study of \cite{sood2026deep}, we compare the
results of an RL-based approach to those of an MVO-based approach, and employ an RL reward function that directly
matches the evaluation metric that we wish to maximize out of sample. In the context of \cite{sood2026deep}'s
total-portfolio
study in which the full portfolio weights are optimized, this metric is the Sharpe ratio, and the reward function is the
differential Sharpe ratio of \cite{moody1998performance}; in the context of our active approach, this metric is the
information ratio, and the reward function is the differential information ratio that we introduce here as a natural
extension of the differential Sharpe ratio to the context of active management.

As a proof of concept, we implement our active RL approach on a universe of 11 SPY GICs sector ETFs. We show that our
active RL agent surpasses both the benchmark and an active MVO-based strategy, for both a cap-weighted benchmark (SPY)
and an equal-weighted benchmark. For both benchmarks, the active RL strategy surpasses the benchmark with an information
ratio above $.5$ and annual active return in the range of $1.7-2\%$.



We envision the implementation of our active-RL strategy here as a prototype for a more general approach that may be
enhanced through the introduction of more sophisticated options-based RL methods, which learn sub-policies suited to
specific investment sub-tasks, and through the introduction of more sophisticated feature-learning and market modeling
with generative AI techniques.

Our study is outlined as follows. Section \ref{related_work} reviews relevant existing literature on reinforcement
learning for portfolio optimization, focusing on the two recent studies by \cite{sood2026deep} and
\cite{yu2026hierarchical} described above. Section \ref{background} reviews relevant concepts from reinforcement
learning, classical mean-variance optimization, and active investing, and provides an in-depth explanation of the
differential information ratio reward function employed here. Section \ref{experiments_methodology} explains the
methodology of our experiments, and Section \ref{experiments_results} presents the results. Section \ref{conclusion},
the Conclusion, summarizes our contributions and discusses avenues for future work.

\section{Related Work} \label{related_work}
Our work here, like that of \cite{sood2026deep}, \cite{yu2026hierarchical}, and most recent literature on RL for
portfolio optimization, relies on RL agents with continuous action spaces, where the actions output by the policy
network serve either directly or indirectly to specify the portfolio weights after the next rebalance
\citep{jiang2017deep,
espiga2025gymfolio, espiga2024systematic, liu2018practical,
chaouki2020deep, lu2023evaluation, ye2020reinforcement, li2019optimistic,
sood2026deep, yu2026hierarchical}.
The most popular such method currently is proximal policy optimization (PPO) introduced by \cite{schulman2017proximal}
but similar methods, such as DDPG, SAC, A2C, A3C, and TRPO have also been explored in the literature. 

Apart from approaches based on continuous action space algorithms, it is worth noting that there also exists a tradition
of using RL agents with discrete action spaces, such as Q-learners, to optimize portfolio allocation. In such
approaches, the action is chosen from a fixed discrete set, which can correspond to the action of buying or selling one
of the $N$ securities in the investment
universe, or to a single cell in some discretization of the space of portfolio weights
\citep{neuneier1997enhancing, lucarelli2020deep, hu2025reinforcement, espiga2024systematic,
espiga2025gymfolio, zhang2019deep}. The first discrete approach is highly limited in that it is constrained
to buy or sell some fixed amount of one security at each re-balance, rather than being able to trade an arbitrary amount
of multiple securities. The second approach faces the problem that the
number of possible discrete actions increases exponentially with the number of securities. For this reason,
discrete-action-space algorithms like Q-learning and similar value-based methods have become less popular than
continuous-action-space approaches in the context of portfolio optimization.

\vspace{5mm}

The recent analysis of \cite{sood2026deep}, which trains a PPO policy to output new portfolio weights at each
re-balance, addresses a commonly occurring mismatch between the reward function optimized by the RL agent, often taken
to include additive risk adjusted returns of the form $R_t = r_t - \lambda (\text{risk})$, where $\lambda$ is a risk
aversion hyperparameter, and the evaluation metric of primary interest in total portfolio (i.e., not active) approaches,
namely the Sharpe Ratio. They do so by employing the
differential Sharpe ratio introduced in \citet{moody1998reinforcement, moody1998performance, moody2001learning} as the
reward function for their RL agent. In addition, they benchmark the RL agent against traditional methods based on MVO,
where the MVO optimization objective is the Sharpe ratio. In their experiment,
they show for a universe of 11 SPY GICs sector indices that the PPO agent outperforms their implementation of the MVO
strategy in terms of Sharpe Ratio, annualized return, and a number of other metrics. Notably, however, they
benchmark their RL agent only against the MVO strategy, but not against the SPY itself.

The analysis of \cite{yu2026hierarchical} adopts a hybrid of active and total portfolio approaches in which the RL agent
(PPO) policy outputs active weights specifically with respect to a static,
equal-weighted benchmark, but where the reward function is defined not in terms of active, benchmark-relative quantities
like active return or tracking error, but in terms of total portfolio quantities like total portfolio return or
volatility. Specifically, the reward function that they use is,

\begin{align} \label{yu_objective}
R_t = r_t - \lambda_1 \text{CVaR}_{.05} - \lambda_2 \sum_{i=1}^{N} w_{t,i}^2 - \lambda_3 \text{TO}_t
\end{align}

\noindent where $r_t$ is the portfolio return at time $t$, $\text{CVaR}_{.05}$ is the conditional value at risk for
quantile $.05$ computed from historical full returns of the portfolio, $\text{TO}_t$ is portfolio turnover for the
re-balance period $t$, $\lambda_1$ is a risk aversion parameter, $\lambda_2$ is a regularization parameter restricting
concentraion of the portfolio, and $\lambda_3$ is a proportionality constant relating transaction cost to turnover.
Their experiments include an $\sim
8$-year backtest on a universe of 9 of the 11 GICs sector ETFs (where the remaining 2 are excluded ostensibly for lack
of sufficient data for the backtest and training periods), where they show that the RL agent outperforms the
equal-weighted benchmark as well as a traditional mean-CVaR strategy (similar to a mean-variance strategy but where
portfolio risk term is quantified in terms of portfolio CVaR rather than variance. Also worth noting is that the
strategy of learning active weights rests specifically on a static equal-weight benchmark where the weights do not
change over time.

\subsection{Our Contributions}

Our study here generalizes that of \cite{yu2026hierarchical} by introducing a fully active approach to RL-based
portfolio optimization, for \textit{arbitrary} dynamical benchmarks (not just static equal-weight), in which not only
the action space, but also the reward function is formulated in terms of active, benchmark-relative quantities.
Following \citet{sood2026deep}, we address the mismatch that often occurs between the out-of-sample evaluation metrics
that tend to be of greatest interest and the optimization objectives or reward functions that are optimized in fitting;
just as \citet{moody1998reinforcement, moody1998performance, moody2001learning, sood2026deep} employ the differential
Sharpe ratio as a per-timestep reward so that the RL agent optimizes Sharpe ratio over the full evaluation period, we
introduce a ``differential information ratio'' that extends the differential Sharpe ratio to the active management
context. For two distinct benchmarks, we show that our active RL approach with differential information ratio reward
surpasses both the chosen benchmark portfolios and MVO-based active strategies based on the same benchmarks. Unlike the
hybrid active-total approach of \cite{yu2026hierarchical}, who do not report the information ratio, we are able to
report out-of-sample information ratios in excess of $.5$ for two distinct benchmarks.

\section{Background} \label{background}

In this section, we review relevant concepts from reinforcement learning and traditional portfolio optimization
theory that are employed in our analysis.

\subsection{Reinforcement Learning}

Reinforcement learning (RL) is the branch of machine learning dedicated to the optimization of sequential
decision-making algorithms based on experience. The traditional theory of RL is formulated in terms of
Markov Decision Processes (MDPs), so we review these first, followed by a brief discussion of the different types of RL
agent, including Proximal Policy Optimization (PPO), which we employ in this study.

\subsubsection{MDPs}

In reinforcement learning, one typically distinghes between an \textit{agent} and its \textit{environment}. The agent
decides at each timestep what action to take and collects rewards based on those actions. The environment determines
which rewards the agent receives in response to its actions based on the \textit{state} of the environment, which
characterizes the conditions under which the agent is choosing its actions, and which changes over time
according to the environment's Markovian \textit{dynamics}.

The RL environment is typically specified in terms of a Markov Decision Process (MDP), defined as a tuple $(\mathcal{S},
\mathcal{A}, P, R, \gamma)$, where

\begin{itemize}
\item $\mathcal{S}$ is the \textit{state space}, the set of possible states of the agent's environment at any given time
(e.g., yesterday's asset returns, market volatility, etc.)
\item $\mathcal{A}$ is the \textit{action space}, the set of possible actions that the agent can take (e.g., the set of
possible values for next-period portfolio weights)
\item $\mathcal{P}(s'|s,a)$ is the \textit{state transition probability} from state $s$ at time $t$ to state $s'$ at
time $t+1$, assuming that action $a$ was taken at $t$ (e.g., probability that assets will have
specific end-of-day returns, given yesterday's returns and portfolio weights) 
\footnote{Note that conditioning only on the previous state and action, rather than the entire history of previous
states and actions, makes the environment dynamics Markovian.}
\item $\mathcal{R}(s,a)$ is the \textit{reward} received for taking action $a$ in state $s$ at some time $t$ (e.g.,
portfolio return, or risk-adjusted return for a single day)
\item $\mathcal{\gamma} \in [0,1]$ is the \textit{discount factor} indicating the decrease in value of a reward received
at timestep $t+1$ instead of timestep $t$ (similar to the time-value of money). 
\end{itemize}

\noindent Given an environment specified by some MDP, the agent decides what action to take based on a
\textit{policy} - i.e., a rule $a = \pi(s)$, which may be stochastic or deterministic, specifying the action $a$ taken
by the agent given the current state $s$ of the environment. The agent learns this policy through experience, which
consists of repeated interaction with the environment \citep{sutton1998reinforcement}.

\subsubsection{Value-Based vs Policy-Based Methods}

There are two broad classes of method for learning a policy in reinforcement learning, known as \textit{value-based} and
\textit{policy-based}:

\begin{itemize}
\item \textbf{Value-Based Methods} determine the agent's policy indirectly by learning an intermediate \textit{value
function} $V(s)$
that
estimates the ``value of being in state $s$'' for a given policy $\pi$, and that represents the total expected future
discounted
reward after being in state $s$; alternatively, value-based methods can rely instead an \textit{action-value function}
$Q(s,a)$ that estimates the ``value of taking action $a$
in state $s$'' for a given policy $\pi$.
For methods based on a value function $V$, the action chosen at given timestep is the one that maximizes the expected
sum $r + \gamma
V(s')$ of the next-step reward plus the discounted value function in the next state $s'$. For methods based on an
action-value function $Q$, such as the famous \textit{Q-learning} algorithm, the action taken in any given
state is the one that maximizes $Q$ for that state, $a = \max_{a \in \mathcal{A}} Q(s,a)$.
\item \textbf{Policy-Based Methods} directly learn the policy function $\pi(s)$ that maps a given state $s$ to the
action $a$ taken in that state, rather than determining the action indirectly based on a value function. The policy is
trained to maximize the expected discounted sum of rewards $\mathbb{E}[\sum_{t=0}^{\infty} \gamma^t R(s_t, a_t)]$, or
some approximation of this objective.
\end{itemize}

\subsubsection{Actor-Critic Methods and Proximal Policy Optimization (PPO)}

One of the most popular and effective RL algorithms across a wide variety of contexts is the proximal policy
optimization (PPO) algorithm introduced by \cite{schulman2017proximal}. This belongs to the broader class of RL methods
known as \textit{actor-critic} methods, which learn both a policy function and a value function concurrently, with the
value function serving mainly as an auxiliary element to aid the policy function's learning. The innovation introduced
by PPO is the ``clipped surrogate" objective function that prevents individual training steps from changing the policy
too much, thereby helping to avoid large updates to the policy that often disrupt training in actor-critic methods.

\subsection{Metrics for Active Investment: Information Ratio, Active Return, and Tracking Error}

With $r_t$ denoting the portfolio return at time $t$, the Sharpe ratio (SR) is defined as the mean excess return
$r^{(p)}_t$ of the portfolio over the risk-free rate $r_t^{(f)}$, divided by the standard deviation of the excess
return:

\begin{equation}
    \mathrm{SR}
    = \frac{\mathbb{E}[r^{(p)}_t-r_t^{(f)}]}
    {\sqrt{\mathbb{E}[{(r^{(p)}_t-r_t^{(f)})}^2]
    -\mathbb{E}[r^{(p)}_t-r_t^{(f)}]^2}}.
\end{equation}

\noindent The information ratio (IR) is like the Sharpe ratio,
but defined with respect to an arbitrarily chosen benchmark whose rate of return will generally vary over time, instead
of with respect to a fixed risk-free rate.

Let $r_t^{(b)}$ denote the benchmark return. Define the active return as

\begin{equation}
    a_t = r_t^{(p)}-r_t^{(b)}.
\end{equation}

\noindent The information ratio (IR) is

\begin{equation} \label{information_ratio}
    \mathrm{IR}
    = \frac{\mathbb{E}[a_t]}
    {\sqrt{\mathbb{E}[a_t^2]
    -\mathbb{E}[a_t]^2}}.
\end{equation}

which is the average active return divided by the tracking error (TE), with tracking error defined as
$\sqrt{\mathbb{E}[a_t^2] -\mathbb{E}[a_t]^2}$. The tracking error is the standard deviation of the portfolio active
return, and constitutes an active measure of portfolio risk analogous to the standard deviation of returns in total
portfolio approaches.

\subsection{Additive Risk-Adjustment} \label{addriskadj}

As \cite{sood2026deep} observe, there is often a mismatch between measures of risk-adjusted return like the Sharpe ratio
- or the information ratio used here - that are used in evaluation of the portfolio performance, and the measures of
risk-adjusted return that are used when optimizing portfolio weights. Whereas the evaluation metrics are
``multiplicative'' in the
sense that they divide a measure of portfolio return by a measure of portfolio risk (equivalently, multiply by the
reciprocal of risk), the optimization objectives are typically ``additive'' in the sense that they subtract a measure of
risk from the portfolio return (equivalently, add the negative of the risk measure). 

In the context of total portfolio approaches, a simple
example of an additive risk-adjusted return objective is (ignoring for simplicity transaction cost or regularization
terms)

\begin{align*}
w_t \cdot r_t - \lambda \ \text{var}(r_t)
\end{align*}

\noindent where $w_t$ are the full portfolio weights at time $t$, $r_t$ are the individual asset returns at time $t$,
$\lambda$ is a risk aversion hyperparameter, and $\text{var}(r_t)$ is a measure of the portfolio variance at time $t$,
which may be computed either from an estimate of the covariance matrix through the formula $\text{var}(r_t) = w_{t}^{T}
\Sigma w_{t}$, or using a rolling sample estimate of realized portfolio returns. Eq. (\ref{yu_objective}) is another
example of this type of reward function, in which the risk term is given by a CVaR measure instead of variance, and
where additional terms associated with transaction cost and regularization of portfolio weights are also included.

Similarly, in the context of active approaches to portfolio management, a simple additive risk-adjusted return objective
is

\begin{align*}
w_t^{a} \cdot a_t - \lambda \ \text{var}(a_t)
\end{align*}

\noindent where $w_t^{a}=w_t^{(p)} - w_t^{(b)}$, $a_t$ are the individual asset active returns at time $t$, $\lambda$ is
a risk aversion hyperparameter, and $\text{var}(a_t)$ is a measure of the variance of active returns with respect to the
benchmark at time $t$ (equal to the portfolio's squared tracking error), which may be computed either from an estimate
of the asset covariance matrix through the formula $\text{var}(a_t) = w_{t}^{a,T} \Sigma w_{t}^{a}$, or using a rolling
sample estimate of realized portfolio active returns.

In the context of traditional, non-RL-based approaches to portfolio optimization, additive measures of risk-adjusted
return are convenient because they lend themselves readily to well-developed quadratic optimization techniques. In the
context of RL-based approaches, they are also convenient because the total risk-adjusted return for an episode of
multiple timesteps decomposes straightforwardly into the sum over timesteps of per-timestep risk-adjusted returns, as
required of reward functions in the standard theoretical framework of RL.

By contrast, evaluation metrics that are often of primary interest in quantifying portfolio performance, such as the
Sharpe ratio and information ratio, do not lend
themselves directly to quadratic optimization since they are not quadratic functions of the portfolio weights, and do
not decompose straightforwardly across timesteps, in the sense that the Sharpe/information ratio
over an extended time period is not generally the sum of Sharpe/information ratios over sub-periods.

\subsection{Mean-Variance Optimization (MVO) for Active Investing}

In long-only applications of mean-variance optimization (MVO) to active investing with respect to some benchmark, to
determine the best active weights for the next rebalance, one typically maximizes an objective consisting of an
additively risk adjusted return, through an optimization of the form,

\begin{align} \label{risk_adjusted_return_mvo}
\text{max}_{w_a} \left[ \mu  w_{a} - \lambda w_a^T \Sigma w_a - \text{tc}(w_{a}, w_{a,prev}) \right],
\end{align}

\noindent where $w_a = w - w_b$ is the portfolio active weight, $\mu$ is a forecast of the expected active return of
the portfolio, $\Sigma$ is a forecast of the asset covariance, $\lambda$ is a risk aversion hyperparameter,
$\text{tc}(w_{a}, w_{a,prev})$ is a transaction cost term, and
$w_a^T \Sigma w_a$ estimates the squared portfolio tracking error
\citep{grinold2000active}.

While the optimization in (\ref{risk_adjusted_return_mvo}) can be performed using standard quadratic
optimization techniques, as noted above there is something of a mismatch between the hyperparameter-dependent,
additively risk-adjusted return
$\mu w_{a} - \lambda w_a^T \Sigma w_a $ optimized there and the information ratio that we hope to maximize in
out-of-sample performance, which is a multiplicatively risk-adjusted, hyperparameter-\textit{in}dependent metric.

Like \cite{sood2026deep}, we address this mismatch by choosing our portfolio weights to optimize the evaluation
metric that we wish to maximize out of sample - in this case, the information ratio - at the expense of needing to
employ somewhat more complicated optimization techniques. Thus, at each rebalance, instead of solving the optimization
\ref{risk_adjusted_return_mvo}, we solve the optimization,

\begin{align} \label{info_ratio_mvo}
\text{max}_{w_a} \left[ \frac{ \mu  w_{a} - \text{tc}(w_{a}, w_{a,prev}) }{ \sqrt{w_a^T \Sigma w_a }} \right],
\end{align}

\noindent subject to the long-only constraints $1^{T}w_a = 0$, $w_a >= -w_b$, where the transaction cost term

\begin{equation}
\text{tc}(w_{a}, w_{a,prev}) = c \left| w_{a} - w_{a,prev} \right|_1,
\end{equation}

\noindent with $c=.0002$, corresponds to a 2-basis-point linear transaction cost; the $1$-norm $| * |_1$ corresponds to
the sum over assets of the absolute differences between the current and previous active weights. With this objective,
the optimization problem is no longer a standard
quadratic optimization, but instead must be solved using alternative optimization techniques. Here, we use Dinkelbach's
algorithm from the theory of fractional programming, which is reviewed in Appendix~\ref{dinkelbach}
\cite{dinkelbach1967nonlinear}, \cite{palomar2025portfolio}.

Following \cite{sood2026deep}, we compute the vector $\mu$ of expected security returns using a rolling
average of historical security returns, and the covariance $\Sigma$ using Ledoit-Wolf shrinkage
on a rolling sample covariance \citep{ledoit2004honey}. For both $mu$ and $\Sigma$, we use exponential weighting for
the average, where the associated time constant is tuned to maximize information ratio on a 4-year validation
period immediately preceding the first window of the $\sim 8$-year test period.

\section{Differential Information Ratio: an RL Reward Function for Active Portfolio Management} \label{diffinfratio}

As mentioned at the end of Section \ref{addriskadj}, neither the Sharpe ratio nor the information ratio lends itself
directly to the mathematical framework of RL. While the cumulative reward that is optimized in RL takes the form of a
sum over individual-timestep contributions, neither the Sharpe ratio nor the information ratio can be expressed as a sum
over timesteps of the Sharpe ratios or information ratios for individual timesteps.

In the context of total-portfolio, RL-based approaches to portfolio optimization, Moody and Saffell introduced the
differential Sharpe ratio as a way of decomposing the Sharpe ratio over an extended episode as a sum of per-timestep
contributions derived from the realized returns at each timestep \citet{moody1998reinforcement,moody1998performance,
moody2001learning,sood2026deep}.

Within the context of active approaches to portfolio management, where the information ratio rather than the Sharpe
ratio is of primary importance, Moody and Saffell's differential Sharpe ratio extends straightforwardly to the
definition of ``differential information ratio'' that we introduce here. The adaptation involves a simple replacement of
the static risk-free rate of return that appears in the Sharpe ratio with the return of the chosen benchmark portfolio.
The presentation of the differential information ratio that we give here thus closely parallels Moody and Saffell's
original treatment of the differential Sharpe ratio, but in an active management context.

By way of preliminaries, assume that IR is computed on a rolling window at each timestep. Using the differential
information ratio, one can approximate the rolling IR at time $t$ as the rolling IR at time $t-1$ plus a differential
approximation to the change in IR over the single timestep between $t-1$ and $t$. Applying this relation recursively,
one can approximate the rolling IR at time $t$ as the sum of per-timestep contributions, each proportional to the
differential IR at that time.

Defining 

\begin{align*}
A_t &\equiv \mathbb{E}[a_t] \\
B_t &\equiv \mathbb{E}[a_t^2], \\
\end{align*}

\noindent the information ratio $I_t$ defined in (\ref{information_ratio}) can be expressed as 

\begin{align*}
I_t = I(A_t, B_t) = \frac{A_t}{\sqrt{B_t - A_t^2}}. 
\end{align*}

\noindent Assume that the expectations $A_t$ and $B_t$ are estimated at each timestep $t$ using an exponential moving
average with constant $\eta$,

\begin{align*}
A_t &= A_{t-1} + \eta (a_t - A_{t-1}) \\
B_t &= B_{t-1} + \eta (a_t^2 - B_{t-1}). \\
\end{align*}

\noindent Defining $\Delta A = a_t - A_{t-1}$ and $\Delta B = a_t^2 - B_{t-1}$, the first-order Taylor approximation
estimating the change in the rolling estimate of $I$ over a single time step is

\begin{align*}
I_t - I_{t-1} &= \eta \left[ \frac{\partial I}{\partial A} \Delta A_t + \frac{\partial I}{\partial B} \Delta B_t \right]
+ \mathcal{O}(\eta^2) \\
&= \eta D_t + \mathcal{O}(\eta^2)
\end{align*}

\noindent where the differential information ratio (IR) $D_t$ is defined as 

\begin{align*}
D_t \equiv \left[ \frac{\partial I}{\partial A}\bigg|_{A_{t-1},B_{t-1}} \Delta A_t + \frac{\partial I}{\partial
B}\bigg|_{A_{t-1},B_{t-1}} \Delta B_t \right]
\end{align*}

\noindent and the partial derivatives are straightforwardly computed to be 

\begin{align*}
\frac{\partial I}{\partial A}\bigg|_{A_{t-1},B_{t-1}} &= \frac{B_{t-1}}{(B_{t-1} - A_{t-1}^2)^{3/2}} \\
\frac{\partial I}{\partial B}\bigg|_{A_{t-1},B_{t-1}} &= - \frac{A_{t-1}}{2(B_{t-1}-A_{t-1}^2)^{3/2}} 
\end{align*}

\noindent giving 

\begin{align*}
D_t &= \frac{2 B_{t-1} \Delta A_t - A_{t-1} \Delta B_t}{2(B_{t-1} - A_{t-1}^{2})^{3/2}} \\
&= \frac{2B_{t-1}}{2(B_{t-1} - A_{t-1}^{2})^{3/2}} a_t - \frac{A_{t-1}}{2(B_{t-1} - A_{t-1}^{2})^{3/2}} a_t^2 \\
&\quad \ \ \ \ \ - \frac{A_{t-1} B_{t-1}}{2(B_{t-1} - A_{t-1}^{2})^{3/2}} \\
&= \frac{B_{t-1}}{(B_{t-1} - A_{t-1}^{2})^{3/2}} \left[a_t - \frac{A_{t-1}}{2B_{t-1}} a_{t}^{2} - \frac{A_{t-1}}{2}
\right]
\end{align*}

\noindent Note that the expression in brackets in the last line consists of three terms: a term proportional to the
active return $a_t$, a term proportional to the time-$t$ contribution to the squared tracking error, $a_t^2$, which
provides time-$t$ risk adjustment, and a time-dependent constant. Thus, like reward functions of the form $a_t - \lambda
(\text{risk})$, the differential IR can be understood as adjusting the contribution of the active return additively by a
proportionality constant times a quadratic risk term. However, it is also important to note a few salient differences:
1) the presence of the overall time-dependent scaling factor $\frac{B_{t-1}}{(B_{t-1} - A_{t-1}^{2})^{3/2}}$, 2) the
presence of the time-dependent risk-aversion multiplier (prior to overall scaling) $\frac{A_{t-1}}{2B_{t-1}}$,
3) the time-dependent constant (prior to overall scaling) $\frac{A_{t-1}}{2}$.

\noindent From the per-timestep differential IR contributions $D_t$, one can compute the IR for an episode of length
$T$, as a sum of contributions over individual time steps:

\begin{align}
I_{T} = \eta \sum_{t=1}^{T} D_t,
\end{align}

\noindent assuming $I_{0}=0$, where $I_0$ is the initial estimate of $I$ without data. 

In summary, $\eta D_t$ represents the contribution of the realized active return $a_t$ at time $t$ to the total
information ratio over the length $T$ of the full episode, while the differential IR $D_t$ alone (without $\eta$)
represents the proportional contribution. Ignoring the overall multiplicative constant $\eta$, which does not affect RL
training, the per-timestep reward $R_t$ associated with active return $a_t$ at time $t$ is given by $R_t = D_t$.
\footnote{The single-timestep active return $a_t$ enters into the computation of $D_{t}$ through $\Delta A$ and $\Delta
B$.}

\section{Experiments - Methodology} \label{experiments_methodology}

Our experiment considers the problem of optimizing monthly portfolio rebalances on a universe of 11 GICs sector SPDR
ETFs, in order to maximize the out-of-sample information ratio with respect to the SPY index. Daily adjusted close
prices for the individual sector ETFs were taken from Yahoo Finance, as were the daily close values for the SPY
index. The out-of-sample period for our study runs over the $\sim 8$-year period from 2018-07-01 to
2026-09-25.

The full universe of ETF tickers consists of XLB (Materials), XLC (Communication Services), XLE (Energy), XLF
(Financials), XLI (Industrials), XLK (Information Technology), XLP (Consumer Staples), XLRE (Real Estate), XLU
(Utilities), XLV (Health Care), XLY (Consumer Discretionary). Adjusted close prices for two of the sector ETFs, XLRE
(Real Estate) and XLC (Communication Services), did not extend fully back to the start of our first training window on
2010-07-01: XLRE launched on 2015-10-08 and XLC on 2018-06-19. We therefore backfilled the prices before each launch
with proxies constructed from the sector constituents - market-cap-weighted combinations of constituents where shares
outstanding data was available for computing market cap, and equal-weighted where it was not. To avoid look-ahead in
the choice of constituents, the proxies use the S\&P 500 sector membership as of 2016-12-30 rather than the current one.
The test period begins on the first month start after XLC's launch, so every test-period return is that of the actual
ETFs; the proxies enter only the training and validation data.

To illustrate the breadth of our active RL methodology, we run our experiments for two distinct benchmarks:
the SPY, and a portfolio with fixed equal weights across the 11 sector ETFs. In the case of the SPY benchmark, which is
cap weighted, we approximate the benchmark weight for each sector ETF - itself a cap-weighted combination of the SPY
constituents of that sector - using a daily linear regression of the SPY daily returns against the ETF
sector returns based on the previous 126 trading days.

For both benchmarks, the total weight that can be turned over at each monthly rebalance is capped at 5\% of total
portfolio weight, close to the cap of 0.25\% per trading day ($\approx 5.25\%$ per month) under which the PPO agents are
trained. The MVO strategies are held to the same 5\% cap.

\subsection{RL methodology}

Training and evaluation of the PPO agent are performed on a rolling basis, with a training period that extends
back to 8 years before the start of each evaluation window. The first evaluation window covers the half year from
2018-07-01 to 2019-01-01; each subsequent one covers a calendar year, from 2019 through 2026 (the last ending on
2026-09-25), for 9 windows in all. The first 6 of the 8 training years are used for fitting, while the last 2 are used
for validation in order to select the model from training with the highest validation reward.

For each benchmark and training window, three distinct PPO models with different random training seeds are trained; the
PPO strategy that we ultimately evaluate is constructed by averaging the portfolio weights from the PPO agents
associated with these three seeds; this weight-averaging procedure was observed to result in portfolios with smaller
tracking error and higher IR than obtained on average from individual-seed portfolios.

By contrast with \cite{sood2026deep} and most continuous-action-space approaches to RL for portfolio optimization, where
the RL policy is trained to output full portfolio weights, in our active approach the RL policy only outputs the active
weights with respect to the chosen benchmark, so that the full portfolio weights are constructed from
the policy outputs as

\begin{equation}
w_p = \frac{\pi(s) + w_b}{|\pi(s) + w_b|_1}
\end{equation}

\noindent where $w_p$ are the full portfolio weights, $w_b$ are the benchmark weights, $\pi(s)$ are the PPO policy
outputs, and $|\pi(s) + w_b|_1$ is a normalization constant to ensure that portfolio weights sum to $1$.

The reward function used in training the PPO is the differential information ratio introduced above,
including a 2-bps linear transaction cost term that is deducted from the active return in the numerator to penalize
large turnovers.

Input features fed to the PPO policy and value functions consist of both 11-dimensional asset-level features, with one
for each of the 11 sector ETFs, and 1-dimensional market-level features. Asset-level features are z-scored cross
sectionally and market-level features are z-scored temporally prior to being fed to the PPO. The raw (i.e., prior to
z-scoring) features that we use are summarized in Table \ref{ppo_features}.

For our RL agent, we rely on the StableBaselines3 implementation of PPO \cite{raffin2021stable}. The PPO policy and
value function networks are both constructed from an MLP network with hidden layers of dimension $[256, 256]$.

\begin{table*}[!tbp]
    \centering
    \begin{tabular}{llcp{0.55\linewidth}}
        \toprule
        & Block & Dim. & Raw signal (before z-scoring) \\
        \midrule
        1 & \texttt{mom\_short\_z} & 11 & Short momentum: mean daily return over the last 20 days \\
        2 & \texttt{mom\_long\_z} & 11 & Long (``12-1'') momentum: mean daily return over $252 - 21 = 231$ days,
        skipping
        the most recent 21 days \\
        3 & \texttt{vol\_z} & 11 & Volatility: standard deviation of daily returns over 20 days \\
        4 & \texttt{mcap\_z} & 11 & Size: log of the ETF's SPY-regression benchmark weight, floored at $10^{-4}$ (a
        proxy for market capitalization) \\
        5 & \texttt{vol\_regime\_z} & 1 & Market volatility regime: the benchmark's annualized realized volatility over
        20 days (at least 10 observations), z-scored over time against the training period's mean and standard deviation
        rather than across ETFs \\
        6 & \texttt{beta\_short\_z} & 11 & Short beta to the benchmark: rolling $\mathrm{cov}(r_i, r^{bench}) /
        \mathrm{var}(r^{bench})$ over 60 days \\
        7 & \texttt{beta\_long\_z} & 11 & Long beta to the benchmark: the same over 252 days \\
        \bottomrule
    \end{tabular}
    \caption{Input features of the PPO policy and value functions: 67 in all, six per-ETF blocks of 11 plus one
    market-wide scalar. Every raw signal is lagged so that the decision on day $t$ uses data through $t-1$ only, and
    each per-ETF block is z-scored across the 11 ETFs on each date. Windows are in trading days. Blocks 5--7 are
    computed from the benchmark the agent is trained against (the SPY-regression or the equal-weighted benchmark);
    \texttt{mcap\_z} uses the SPY-regression weights in both cases, since equal weights would make it identically
    zero.}
    \label{tab:features}
    \label{ppo_features}
\end{table*}

\subsection{MVO methodology}

For each of the two benchmarks, we compare the performance of the active PPO strategy to that of an
active MVO strategy that is optimized to learn active weights with respect to the same benchmark. Our implementation of
the MVO strategy here follows that of \cite{sood2026deep} in how it computes the expected mean vector $\mu$ and expected
covariance matrix $\Sigma$ - the former as the rolling mean of asset returns and the latter as a rolling sample
covariance with Ledoit-Wolf shrinkage. In our experiments we use exponential weighting for the rolling mean and sample
covariance, where a single time constant $\tau$ of the exponential weighting, shared by the mean and the covariance, is
chosen from $\{30, 60, 90, 120, 150, 250, 360\}$ trading days to maximize the net IR on a 4-year validation period
immediately preceding the start of the first test window, from 2014-07-01 to 2018-07-01, at the same 5\% turnover cap.
We perform a separate tuning for each benchmark; it selects $\tau = 150$ days for the cap-weighted benchmark and
$\tau = 360$ days for the equal-weighted one.

Following \cite{sood2026deep}, our implementation of MVO optimizes a non-quadratic objective function. In their
case, the objective is the Sharpe ratio, whereas in ours it is the information ratio with a 2bps linear transaction cost
deducted from the active portfolio return in the numerator (\cite{sood2026deep} do not include t-cost in their
analysis). The optimization problem takes the general form,

\begin{equation}
\text{max}_{w_a} \left[ \frac{N(w_a)}{D(w_a)} \right]
\end{equation}

\noindent subject to $w_a \in C$, where $N(w_a)$ is concave, $D(w_a)$ is convex, and the optimization region $C$ is
convex. This general form can be solved using the Dinkelbach method described in
Appendix~\ref{dinkelbach}, as we do here \citep{dinkelbach1967nonlinear,palomar2025portfolio}.
For our specific application, we have 

\begin{equation}
N(w_a) = \mu w_a - c \left| w_a - w_{a,prev} \right|_1
\end{equation}

\noindent  where $\mu$ is an estimate of expected
asset returns based on a rolling exponential moving average of historical asset returns, $c=.0002$ specifies a 2 bps
linear transaction cost. For the denominator, we have 

\begin{equation}
D(w_a) = \sqrt{w_a^T \Sigma w_a},
\end{equation}

\noindent where $\Sigma$ is computed using Ledoit-Wolf shrinkage on a rolling exponentially weighted sample estimate of
the asset-level covariance matrix \citep{ledoit2004honey}. For the constraint set $C$, we have

\begin{equation}
C = \{ 1^T w_a = 0, w_a \geq -w_b \}
\end{equation}

\noindent which is a convex set as required by the Dinkelbach method.

\section{Results} \label{experiments_results}
\captionsetup{font=footnotesize} 



In our experiments, our active-weight PPO agent trained on differential information ratio reward
outperforms both the SPY and equal-weighted benchmarks, as well as MVO-based active strategies optimized against these
same benchmarks. In this section, we summarize the out-of-sample-performance of our active RL approach as compared with
both the benchmarks used to train them and against MVO strategies based on the same benchmarks, as well as providing
both asset-level and feature-level attributions of portfolio performance.

\subsection{Out-of-Sample Evaluation Metrics}

In this subsection, we report out-of-sample performance on the $\sim 8$-year test period from 2018-07-01 to 2026-09-25,
for both PPO-based and MVO-based active strategies, with respect to both cap-weighted (SPY) and equal-weighted
benchmarks, with a turnover cap of $5\%$ of total portfolio weight per monthly rebalance.

\subsubsection{SPY and SPY Proxy Benchmarks}
We compare the performance of our active-RL agent to that of the SPY and of the SPY proxy based on the weights
that we compute using the rolling regression described above. Due to the 126-day rolling regression, there can be a lag
between the SPY proxy and the SPY itself when SPY undergoes more rapid shifts, so that the proxy while very close to the
SPY performance, deviates from it slightly. The out-of-sample performance of the active RL agent against the proxy is
the more reliable measure of the agent's skill since it is the proxy weights, rather than the exact SPY weights
themselves, that are used in training the agent.

In our experiments against the regression-based SPY proxy, our active RL agent produces an information ratio of $.692$
and an active return of $2.02\%$. The corresponding active MVO strategy, under the same turnover cap, produces an
information ratio of $.204$ and an active return of $.30\%$. All figures are computed on an annualized basis over the
full $\sim 8$-year test period, net of transaction cost.

In our experiments benchmarking against SPY, our active RL agent produces an information ratio of $.59$ and an active
return of $1.87\%$. The active MVO strategy, under the same turnover cap, produces an information ratio of $.08$ and an
active return of $.15\%$. All figures are computed on an annualized basis over the full $\sim 8$-year test period, net
of transaction cost.

\begin{figure*}[!tbp]
    \centering
    \includegraphics[width=\linewidth]{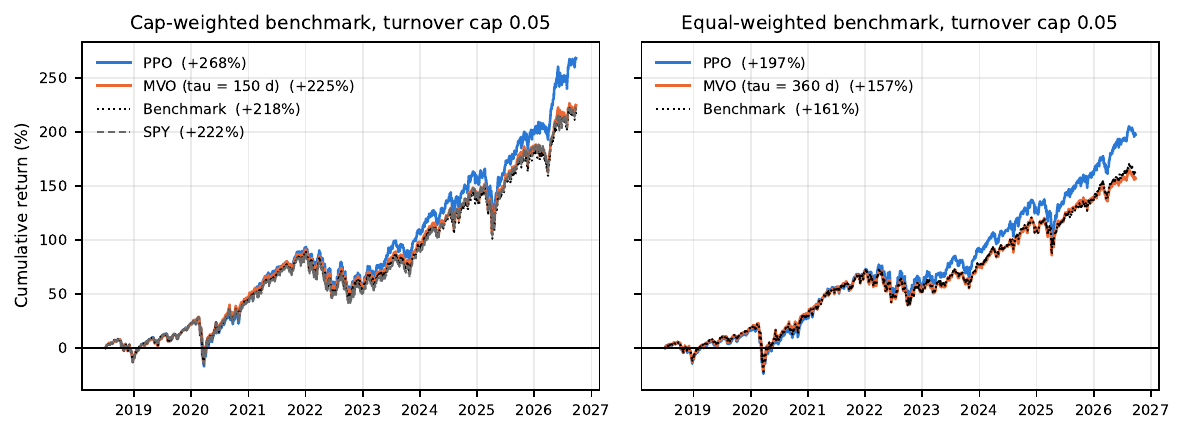}
    \caption{Cumulative return, net of costs, over the test period 2018-07-02 to 2026-09-25, of the seed-averaged PPO
    portfolio, the IR-optimal MVO and the benchmark, with a turnover cap of 0.05 per monthly rebalance. Left:
    cap-weighted benchmark, with SPY also shown. Right: equal-weighted benchmark. Both panels share their axes; each
    legend gives the series' final cumulative return.}
    \label{fig:cum_ret_grid}
\end{figure*}

See Panels A and B of Table~\ref{tab:metrics} for a more comprehensive set of test set metrics, and the left panel of
Fig \ref{fig:cum_ret_grid} for a combined time series plot of the cumulative return series for PPO (i.e., active RL
agent), MVO, SPY, and cap-weighted SPY proxy.

\subsubsection{Equal-Weight Benchmark}
In our experiments benchmarking against the equal-weighted portfolio of GICs sector ETFs, our active RL agent produces
an information ratio of $.69$ and an active return of $1.73\%$. The corresponding active MVO strategy, under the same
turnover cap, produces an information ratio of $-.10$ and an active return of $-.18\%$. All figures are computed on an
annualized basis over the full $\sim 8$-year test period, net of transaction cost.

See Panel C of Table~\ref{tab:metrics} for a more comprehensive set of evaluation
metrics. A combined time series plot of the cumulative return series for PPO, MVO, and equal-weighted benchmark is
shown in the right-side panel of Fig \ref{fig:cum_ret_grid}.

\subsection{Interpretability and Performance Attribution}

\begin{figure*}[p]
    \centering
    \includegraphics[width=\linewidth, height=0.42\textheight,
    keepaspectratio]{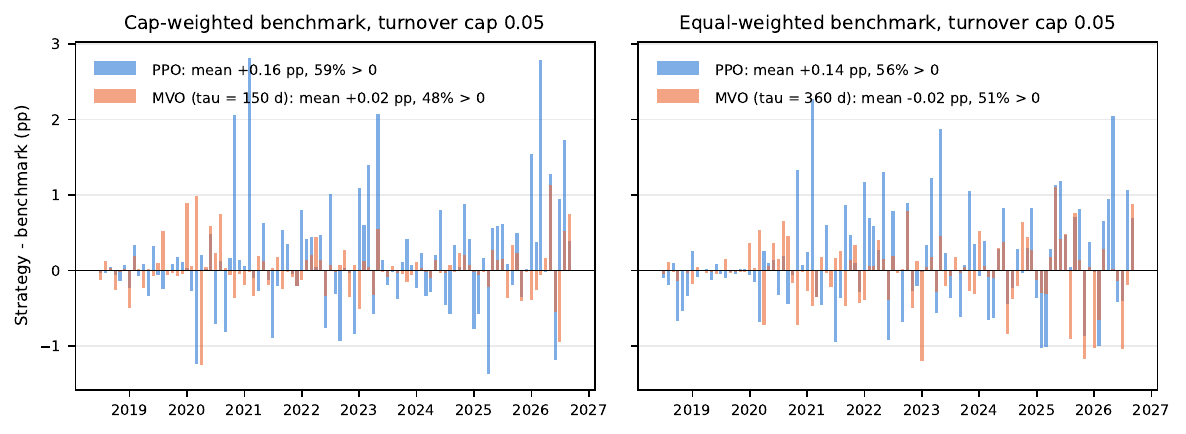}
    \caption{Monthly net active return of the seed-averaged PPO portfolio and the IR-optimal MVO, overlaid, over the
    test period 2018-07-02 to 2026-09-25, with a turnover cap of 0.05 per monthly rebalance. A month's active return is
    the strategy's compounded net return over the calendar month minus the benchmark's, in percentage points. Left:
    against the cap-weighted benchmark. Right: against the equal-weighted benchmark. Both panels share their axes; each
    legend gives the mean monthly active return and the share of months it is positive.}
    \label{fig:monthly_active_grid}

    \vspace{2em}
    \includegraphics[width=\linewidth, height=0.42\textheight,
    keepaspectratio]{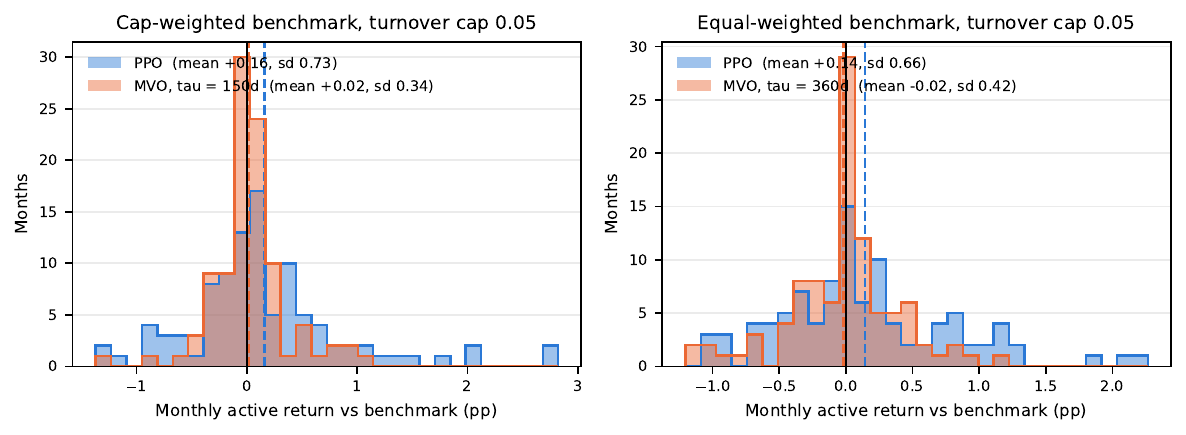}
    \caption{Histograms of the monthly net active return of the seed-averaged PPO portfolio and the IR-optimal MVO, on
    bins shared within each panel, over the test period 2018-07-02 to 2026-09-25, with a turnover cap of 0.05 per
    monthly rebalance. Left: against the cap-weighted benchmark. Right: against the equal-weighted benchmark. Dashed
    vertical lines mark each series' mean; the legend gives its mean and standard deviation, in percentage points. Each
    panel has its own axes.}
    \label{fig:monthly_active_hist_grid}
\end{figure*}

Fig \ref{fig:monthly_active_grid} shows the breakdown of active returns on a monthly basis for PPO and MVO, and for both
cap-weighted (SPY proxy) and equal-weighted benchmarks. Fig \ref{fig:monthly_active_hist_grid} shows corresponding
histograms of monthly active return.

\begin{figure*}[p]
    \centering
    \includegraphics[width=\linewidth, height=0.42\textheight,
    keepaspectratio]{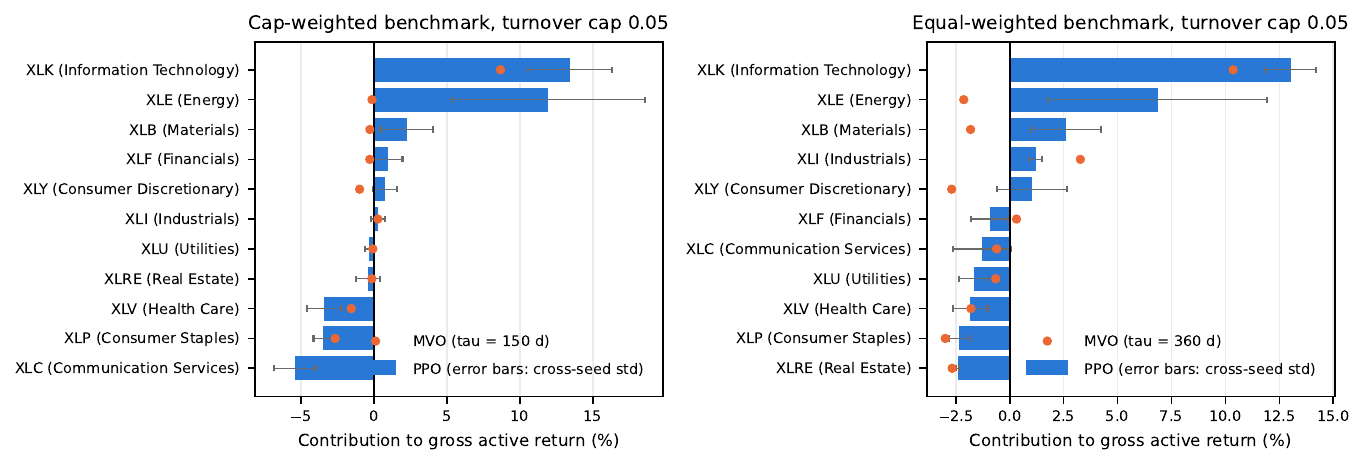}
    \caption{Per-sector contribution to the gross active return over the test period 2018-07-02 to 2026-09-25, with a
    turnover cap of 0.05 per monthly rebalance: the sector ETF's active weight times its daily return, summed over days.
    Bars show the seed-averaged PPO portfolio, with error bars giving the standard deviation of the individual seeds'
    contributions; dots show the IR-optimal MVO. Left: against the cap-weighted benchmark. Right: against the
    equal-weighted benchmark. Sectors are labelled by their Select Sector SPDR ticker and GICS sector name, and sorted
    by
    PPO's contribution within each panel.}
    \label{fig:sector_attr_grid}

    \vspace{2em}
    \includegraphics[width=\linewidth, height=0.42\textheight,
    keepaspectratio]{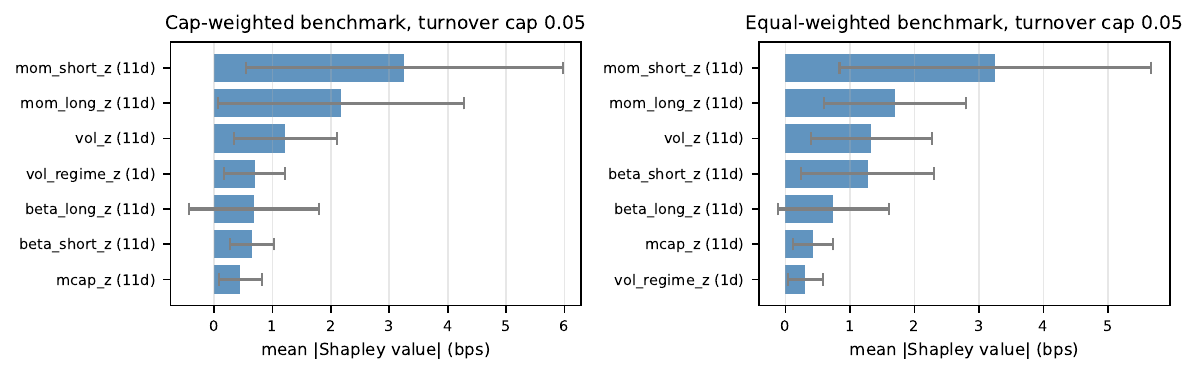}
    \caption{Exact Shapley importance of each block of the PPO policy's input features for the seed-averaged PPO
    portfolio's monthly gross active return, over the test period 2018-07-02 to 2026-09-25, with a turnover cap of 0.05
    per monthly rebalance. Each block groups one z-scored feature across the 11 ETFs (short and long momentum,
    volatility, market cap, short and long beta), plus the one-dimensional volatility regime. A block left out of a
    coalition is set to its mean over the window's test dates, and the realized returns are held fixed. Bars give the
    mean $|\phi|$ over each window's monthly rebalances, averaged over the 9 test windows (the half-year 2018 window and
    the eight calendar years 2019--2026), in basis points; error bars give the standard deviation across windows. Left:
    against the cap-weighted benchmark. Right: against the equal-weighted benchmark. Measured against SPY instead, the
    importances are identical to the left panel: SPY's return does not depend on the policy's inputs, so it cancels from
    every Shapley value.}
    \label{fig:shap_grid}
\end{figure*}

To aid interpretability of the results, Fig \ref{fig:sector_attr_grid} shows for PPO and MVO and both benchmarks the
breakdown of portfolio active return across the 11 sector ETFs, with each bar indicating the sum of sector active weight
times sector return across the full evaluation period. There we see that the Information Technology and Energy sectors
provide the greatest positive impact on PPO's active return for both benchmarks.

As a further aid to interpretability, Fig \ref{fig:shap_grid} shows for PPO and MVO and both benchmarks the exact
Shapley values of the portfolio active return, taken as the target prediction, with respect to the 7 distinct blocks of
PPO input features, where SHAP values are aggregated across the full test period.


\begin{table*}[!tbp]
    \centering
    \setlength{\tabcolsep}{2.5pt}
    \small
    \begin{tabular}{lccccccccc}
        \toprule
        & \makecell{Information\\Ratio, Net\\(Ann.)} & \makecell{Information\\Ratio, Gross\\(Ann.)} &
        \makecell{Active\\Return, Net\\(Ann., \%)} & \makecell{Active\\Return, Gross\\(Ann., \%)} &
        \makecell{Tracking\\Error, Net\\(Ann., \%)} & \makecell{Tracking\\Error, Gross\\(Ann., \%)} &
        \makecell{Total\\Return\\(Ann., \%)} & \makecell{Volatility\\(Ann., \%)} & \makecell{Sharpe\\Ratio\\(Ann.)} \\
        \midrule
        \multicolumn{10}{l}{\textbf{Panel A: Benchmark = cap-weighted benchmark (SPY-regression weights)}} \\
        \midrule
        PPO & 0.692 & 0.697 & 2.02 & 2.03 & 2.91 & 2.91 & 17.19 & 20.35 & 0.882 \\
        MVO & 0.204 & 0.214 & 0.30 & 0.31 & 1.47 & 1.47 & 15.41 & 19.41 & 0.836 \\
        \cmidrule(lr){1-10}
        Cap-weighted benchmark & -- & -- & -- & -- & -- & -- & 15.11 & 19.21 & 0.829 \\
        \midrule\midrule
        \multicolumn{10}{l}{\textbf{Panel B: Benchmark = SPY (total return)}} \\
        \midrule
        PPO & 0.587 & 0.591 & 1.87 & 1.88 & 3.18 & 3.18 & 17.19 & 20.35 & 0.882 \\
        MVO & 0.078 & 0.086 & 0.15 & 0.16 & 1.91 & 1.91 & 15.41 & 19.41 & 0.836 \\
        \cmidrule(lr){1-10}
        SPY & -- & -- & -- & -- & -- & -- & 15.30 & 19.16 & 0.839 \\
        \midrule\midrule
        \multicolumn{10}{l}{\textbf{Panel C: Benchmark = equal-weighted portfolio of the 11 sector ETFs}} \\
        \midrule
        PPO & 0.686 & 0.691 & 1.73 & 1.74 & 2.52 & 2.52 & 14.19 & 18.67 & 0.805 \\
        MVO & $-0.098$ & $-0.091$ & $-0.18$ & $-0.17$ & 1.85 & 1.85 & 12.17 & 18.00 & 0.729 \\
        \cmidrule(lr){1-10}
        Equal-weighted benchmark & -- & -- & -- & -- & -- & -- & 12.37 & 17.99 & 0.739 \\
        \bottomrule
    \end{tabular}
    \caption{Test-period performance, 2018-07-02 to 2026-09-25, with a turnover cap of 0.05 per monthly rebalance for
    both strategies. Panels A and B: the cap-weighted runs, with active metrics measured against the cap-weighted
    benchmark they are trained against (the rolling SPY-regression weights; Panel A) and against SPY's total return
    (Panel B); MVO uses $\tau = 150$ days. Panel C: the equal-weighted runs, with active metrics measured against the
    equal-weighted benchmark; MVO uses $\tau = 360$ days. Total return (annualized, geometric), volatility and Sharpe
    ratio (rf = 0) are net of costs, and are the same in Panels A and B.}
    \label{tab:metrics}
\end{table*}


\FloatBarrier

\FloatBarrier

\FloatBarrier

\FloatBarrier
\captionsetup{font=normalsize} 

\section{Conclusion} \label{conclusion}

In this study we have introduced a novel ``active" approach to RL for portfolio
optimization, in which the RL policy outputs active rather than full portfolio weights, and is trained on a reward
function formulated exclusively in terms of active variables. The advantage of this active RL approach relative to the
much more common total portfolio approaches is that, rather than having to learn the full portfolio weights on its own
from scratch, the RL agent is tasked with the more modest and achievable goal of learning perturbations or tilts to the
benchmark weights that help it surpass the benchmark performance.

We introduced the differential information ratio reward function as a direct extension to the context of active
management of the differential Sharpe ratio. This enabled us to address a common mismatch between the evaluation metric
of interest and the reward function optimized by the RL agent.

In our experimental study, which considered portfolio performance over a universe of 11 GICs sector ETFs over a period
of roughly 8 years, our active RL approach surpassed both the benchmark and an MVO-based active strategy optimized
against the same benchmark, for both SPY and equal-weighted benchmarks. It is noteworthy that by
adopting an active rather than a total portfolio RL-based approach, we were able to surpass the SPY benchmark using only
a relatively conventional, hand-constructed feature set.

\subsection{Future Work}
We envision the implementation of our strategy here as a prototype for a more general approach to active RL that allows
for enhancement in multiple directions. In future work, we intend to incorporate more sophisticated
options-based RL methods, in which dedicated sub-policies can be learned for specific investment sub-tasks such as
investing in different types of market condition. In addition, we intend to explore the application of generative AI
methods to enable more sophisticated feature-learning and market modeling in the agent's environment. Lastly, we intend
to explore techniques for applying RL to larger universes, in such a way that learning is not significantly disrupted by
the high dimensionality of the feature space.

\section*{Acknowledgement}
The views expressed here are those of the authors alone and not of BlackRock, Inc.

\bibliographystyle{aaai_like}
\bibliography{references}

\clearpage
\appendix

\section{Optimization of Ratios with Fractional Programming and Dinkelbach's Algorithm} \label{dinkelbach}

The objective function (\ref{info_ratio_mvo}) fits the general form required by Dinkelbach's algorithm from the general
theory of fractional programming,

\begin{align*}
\text{max}_{x \in C}  N(x) / D(x)
\end{align*}

\noindent with $C$ convex, $N(x)$ concave, $D(x)$ convex and strictly positive on $C$. Dinkelbach's algorithm makes use
of the auxiliary function

\begin{align*}
F(t) = \text{max}_{x \in C} \left[ N(x) - t D(x) \right],
\end{align*}

\noindent which is convex for $t \geq 0$, continuous, and strictly decreasing in $t$. Importantly, $F(t^{*})=0$ if and
only if $t^{*}=\text{max}_{x} \frac{N(x)}{D(x)}$, so that the original ratio maximization problem is equivalent to
finding the unique root $t^{*}$ of the equation $F(t^{*})=0$. Since $F(t)$ is convex for $t \geq 0$, for fixed $t \geq
0$, we can find $F(t)$ using standard convex optimization techniques. Starting from an initial value $t_0=0$, the
algorithm proceeds iteratively until $|t_k - t_{k-1}| < \varepsilon$ for some $\epsilon$. Each iteration of the
algorithm consists of 1) finding $x_k = \argmax_{x \in C} \big[\, N(x) - t_k\, D(x) \,\big]$ using standard convex
optimization techniques, and 2) updating $t_{k+1} = \max(0,\frac{N(x_k)}{D(x_k)})$ (see Algorithm~\ref{alg:dinkelbach}
for
pseudo-code) \citep{dinkelbach1967nonlinear, palomar2025portfolio}.

\begin{algorithm}[!htbp]
\caption{Dinkelbach's algorithm for $\max_{x \in C} N(x)/D(x)$}
\label{alg:dinkelbach}
\begin{algorithmic}[1]
\Require $C$ convex; $N$ concave on $C$; $D$ convex and strictly positive on $C$; tolerance $\varepsilon > 0$
\Ensure $x^\star$ maximizing $N(x)/D(x)$ over $C$
\State $t_0 \gets 0$ 
\State $k \gets 0$
\Repeat
    \State $x_k \gets \displaystyle \argmax_{x \in C} \big[\, N(x) - t_k\, D(x) \,\big]$ 
    \State $t_{k+1} \gets N(x_k) / D(x_k)$
    \State $t_{k+1} \gets \max(0, t_{k+1})$ 
    \State $k \gets k + 1$
\Until{$|t_k - t_{k-1}| < \varepsilon$}
\State \Return $x^\star \gets x_{k-1}$, $\ t^\star \gets t_k$
\end{algorithmic}
\end{algorithm}

\end{document}